\documentclass[aps,twocolumn, superscriptaddress, english, nofootinbib, 10pt]{revtex4-2}
\usepackage [latin1]{inputenc}
\usepackage{graphicx}% Include figure files
\usepackage{dcolumn}% Align table columns on decimal point
\usepackage{bm}% bold math
\usepackage{amsmath}
\usepackage{hyperref}
\usepackage[dvipsnames]{xcolor}
\usepackage{xspace}

\newcommand{\hpix}{{\tt HEALPix}\xspace}

\newcommand{\beeq}{\begin{equation}}
\newcommand{\eneq}{\end{equation}}
\newcommand{\nnn}{\nonumber \\}

\newcommand{\hatJ}{\hat{J}}
\newcommand{\hatb}{\hat{b}}
\newcommand{\mm}{\mathrm{m}}
\newcommand{\HH}{\mathcal{H}}
\newcommand{\planck}{{\sl Planck}\xspace}

\newcommand{\tightmath}{\medmuskip=2.5mu\thickmuskip=4mu}

\usepackage{hyperref}% add hypertext capabilities
\begin{document}

\title{Measurement of the Weyl potential from the cross correlation of tomographic galaxy samples and CMB lensing}

\author{Nastassia Grimm}
\email{nastassia.grimm@physics.ox.ac.uk}
\author{Lea Harscouet}
\author{David Alonso}
\affiliation{Department of Physics, University of Oxford, Denys Wilkinson Building, Keble Road, Oxford OX1 3RH, United Kingdom}

\date{\today}% It is always \today, today,

\begin{abstract}
 We study the evolution of the Weyl potential $\Psi_W\equiv(\Psi+\Phi)/2$ on large scales by combining measurements of the Cosmic Microwave Background (CMB) lensing convergence and tomographic samples of galaxies covering the redshift range $z<3$. The resulting constraints are well compatible with the evolution predicted by a $\Lambda$CDM universe governed by general relativity, using \planck constraints for cosmological parameters. The only exception is a mild discrepancy of $2.5\sigma$ at $z_{\rm eff}=0.47$, in the first Luminous Red Galaxy bin of the DESI Legacy Survey.  Performing a global fit, the amplitude of the Weyl potential evolution with respect to the prediction of general relativity is measured to be $A_J=0.936\pm0.041$, in agreement with $A_J=1$ at $1.6\sigma$. In terms of the $(\mu,\Sigma)$ parametrization of modified gravity theories, the value of $\Sigma$ today is $\Sigma_0=-0.164\pm0.093$, assuming deviations from unity track the dark energy abundance. Our results are robust against CMB lensing systematics as well as non-linear and scale-dependent galaxy bias. These measurements complement past constraints on the Weyl potential in terms of the use of CMB lensing (as opposed to cosmic shear), the wider redshift range covered, and the treatment of non-linear galaxy and matter clustering. 
\end{abstract}

\maketitle

\section{Introduction}\label{sec:intro}
  Using large-scale structure observations to search for deviations in the theory of gravity with respect to General Relativity (GR) has been a long-standing goal of the cosmology community \cite{1106.2476,koyama_mg,1902.10503}. It would allow us to probe gravity on scales much larger than those where GR has already been tested to exquisite precision (e.g.~via Solar System tests \cite{1403.7377}). This goal can be achieved by exploiting not only the large volumes probed by modern cosmological galaxy surveys but also by combining observations of different large-scale structure probes sensitive to complementary aspects of gravity \cite{1509.07816,1610.09290}.

  A particularly powerful example is the combination of galaxy clustering, tracing the distribution and growth of large-scale matter fluctuations via gravity, and gravitational lensing, which probes the metric fluctuations governing the propagation of light. While the clustering of matter is governed by the Poisson equation, which involves the time distortion of the metric $\Psi$ (i.e.~the  Newtonian potential), the propagation of massless particles is determined by the sum of the time and spatial distortions, the so-called Weyl potential $\Psi_W=(\Phi+\Psi)/2$ \cite{Tutusaus:2023aux,2607.07777}. Within GR, and in the absence of sources of anisotropic stress, $\Psi=\Phi=\Psi_W$ holds, and deviations from this relation would constitute a signature of modified gravity. Methods to extract clean constraints on the time- and scale-dependence of $\Psi_W$ independently of $\Psi$ are therefore important for modified gravity studies. In Ref.~\cite{Tutusaus:2022cab}, a method was developed to measure the evolution of the Weyl potential by combining the galaxy clustering auto-correlation and the cross-correlation between the galaxy overdensity and weak lensing shear measurements, without the need to invoke a specific modified gravity model. Using data from the first three years of the Dark Energy Survey (DES), Ref.~\cite{Tutusaus:2023aux} placed constraints on the evolution of $\Psi_W$, recovering low-redshift amplitudes in moderate tension $(\sim2-3\sigma$) with the GR predictions derived from primary CMB data within the $\Lambda$CDM model. Ref.~\cite{Rosatello:2026znt} showed the robustness of these measurements when changing the background $\Lambda$CDM to the $w_0w_a$CDM model, although the tension is reduced to $\sim1.7-2.2\sigma$ by lowering the theory prediction. Similar measurements have been reported by Ref.~\cite{Zhang:2026gcg}. Other model-independent approaches have been proposed in the same vein in the literature, such as the so-called $E_G$ and $D_G$ statistics, which are also sensitive to the evolution of $\Psi_W$ \cite{Zhang:2007nk,1507.05551,1812.09546,2306.17268,2401.12971,2403.13709,2405.12795,2511.19194}.

  Making this measurement reliably requires tackling a number of challenges, however. First, galaxies trace the matter fluctuations linearly only on large scales, $k\lesssim0.1\,{\rm Mpc}^{-1}$, and the contributions from non-linear, scale-dependent, and stochastic bias at any given scale depend on the details of the galaxy sample under study. The non-linear clustering of matter is also relevant: while we can make predictions for the non-linear matter power spectrum for specific families of modified gravity models \cite{0807.2462,2210.01094,2404.11471}, doing so in a model-independent way is a more difficult prospect. 
  This task is then made harder by the impact of baryonic processes, typically leading to a small-scale suppression in the spectrum of up to $\sim20-30\%$ at $k\sim5\,{\rm Mpc}^{-1}$ \cite{1104.1174,1402.4461,1905.06082}. Other sources of astrophysical uncertainties, such as intrinsic galaxy alignments in the case of cosmic shear, must also be taken into account.

  The aim of this paper is to address these challenges, and to present robust and model-independent measurements of the Weyl potential evolution over a broader range of redshifts than explored in past work. To achieve this, we will combine the clustering of photometric galaxy samples, with well-known redshifts, with CMB lensing data, immune to intrinsic alignments. Furthermore, our analysis will employ a flexible bias model, presented in Ref.~\cite{Maleubre:2025cbk}, and shown to be able to efficiently marginalize over the impact of non-linear biasing and clustering, as well as baryonic effects, regardless of the details of the galaxy sample under study. This allows us to interpret the resulting measurements in terms of purely linear perturbations, where reliable predictions for $\Psi_W$ may be produced by any given modified gravity model, and where the agreement with GR predictions may be robustly quantified.

  This paper is structured as follows: Section \ref{sec:formalism} describes the formalism used to parametrize the evolution of the Weyl potential in terms of the so-called $\hat{J}$ parameter. The galaxy and CMB datasets used are described in Section \ref{sec:data}, while Section \ref{sec:methods} presents the methods used to measure $\hat{J}$ from these data. The results of this analysis, and their interpretation in terms of GR and modified gravity theories are presented in Section \ref{sec:results}. We conclude in Section \ref{sec:conclusion}.

\section{Formalism}\label{sec:formalism}
  The cross-correlation between the $i$-th galaxy clustering bin and the CMB lensing convergence is given by:
  \begin{align}
    C_\ell^{g\kappa} =\frac 32 \int \frac{\mathrm d\chi}{\chi^2}\, &q_{g,i}(z) \HH^2(z) \Omega_\mm(z)
    P_{g\mm}(k_\ell,z) \nnn
    &\times \frac{\chi(z)(\chi_{\rm CMB}-\chi(z))}{\chi_{\rm CMB}}\,, \label{eq:Cl_standard}
  \end{align}
  where $\HH(z)$ is the conformal Hubble parameter, $\chi_{\rm CMB}$ is the comoving distance to the CMB, and $q_{g,i}(z)$ is the galaxy clustering kernel of the $i$-th bin, i.e.~
  \beeq
    q_{g,i}(z)=\HH(z)(1+z)n_{g,i}(z)\,,
  \eneq
  with $n_{g,i}(z)$ being the normalized redshift distribution of galaxies
  %being the galaxy number density
  in the $i$-th bin. $P_{g\mm}(k,z)$ is the cross-power spectrum between the galaxy and matter overdensities, with $k_\ell\equiv(\ell+1/2)/\chi$ in the Limber approximation \cite{1953ApJ...117..134L}. The expression above assumes that the evolution of the Weyl potential, $\Psi_W \equiv (\Phi+\Psi)/2$, is determined by GR throughout all redshifts, and that it can therefore be related to the matter overdensity through the Poisson equation. 
  
  To generalize this equation in a non-GR setting, we follow the approach developed in Ref.~\cite{Tutusaus:2022cab}:
  \begin{enumerate}
    \item First, we assume that at some redshift $z_\ast$, a matter-dominated Universe governed by GR is recovered, where $\Omega_\mm(z_*)=1$. For convenience we also define the effective ``Weyl overdensity'' $\delta_W$, related to the Weyl potential through the same Poisson equation that relates the true matter overdensity and the Newtonian potential:
    \begin{equation}
      \nabla^2\Psi_W\equiv\tfrac{3}{2}\HH^2\Omega_\mm\,\delta_W. \label{eq:delta_W}
    \end{equation}
    Eq.~\ref{eq:Cl_standard} would then be generalised by replacing $P_{g\mm}(k,z)$ by the cross-spectrum between the galaxy overdensity and $\delta_W$, which we will label $P_{gW}(k,z)$.
    \item In GR, at the linear level, the Weyl overdensity $\delta_W$ evolves in proportion to  the linear growth factor $D_1(z)$ of matter. %In GR, at the linear level, the Weyl potential (and hence $\delta_W$) evolves in proportion to $D_1(z)\Omega_{\rm m}(z)$, where $D_1$ is the linear growth factor. 
    Combining this with Eq.~\eqref{eq:delta_W}, we can  parametrize departures from the GR behavior by writing the transfer function, describing the redshift evolution of $\Psi_W$, as
    \begin{equation}\label{eq:tpsi}
      T^L_{\Psi_W}(k,z)=\frac{\HH^2(z)\,J(z)}{\HH^2(z_*)\,D_1(z_*)}T^L_{\Psi_W}(k,z_*).
    \end{equation}
    Here, the function $J(z)$ is left free, and not restricted to its GR form $J_{\rm GR}(z)=D_1(z)\Omega_\mm(z)$. The superscript $L$ denotes that this relation holds for the \emph{linear} transfer function. Note that, in general, $J$ can depend both on redshift and scale $k$, but  we neglect the latter for simplicity here.
    \item We relate the linear transfer function to the non-linear transfer function through a boost function $B(k,z)$. Furthermore, we assume this boost function to be the same as that relating the linear and non-linear gravitational potential (or the matter overdensity). $B(k,z)$ is defined as
    \begin{equation}
      B(k,z)\equiv\left(\frac{T_{\Psi_W}(k,z)}{T^L_{\Psi_W}(k,z)}\right)^2=\left(\frac{T_{\Psi}(k,z)}{T^L_{\Psi}(k,z)}\right)^2.
    \end{equation}
  \end{enumerate}
  With this, the galaxy-$\delta_W$ power spectrum can be written in terms of the galaxy-matter power spectrum as
  \begin{equation}
    P_{gW}(k,z)=P_{g\mm}(k,z)\frac{J(z)}{\Omega_\mm(z)\,D_1(z)},
  \end{equation}
  and the galaxy-convergence power spectrum reads:
  \begin{align}\label{eq:clgm}
    C_\ell^{g\kappa} =\int \frac{\mathrm d\chi}{\chi^2}\,q_{g,i}(z)\,q_\kappa(\chi)\,\frac{J(z)}{D_1(z)}
    P_{g\mm}(k_\ell,z),
  \end{align}
  where, for brevity, we have introduced the CMB lensing kernel\footnote{Given our convention, particularly the absorption of the factor $\Omega_\mm(z)$ into the generic function $J(z)$, this expression for the CMB lensing kernel differs from most definitions found elsewhere in the literature.}
  \begin{equation}
    q_\kappa(\chi)\equiv\frac 32 \HH^2(z)\frac{\chi(z)(\chi_{\rm CMB}-\chi(z))}{\chi_{\rm CMB}}\,.
\end{equation}
  In turn, the galaxy-galaxy angular power spectrum is
  \begin{equation}\label{eq:clgg}
    C_\ell^{gg}=\int\frac{\mathrm d\chi}{\chi^2}q_{g,i}^2(z)\,P_{gg}(k_\ell,z)
  \end{equation}
  
  We must now consider how to model $P_{gg}(k,z)$ and $P_{g\mm}(k,z)$, crucially accounting for the impact of non-linear, scale-dependent, and stochastic galaxy bias, in addition to non-linear effects in the clustering of matter. Recent work by Ref.~\cite{Maleubre:2025cbk} showed empirically that reliable constraints on the large-scale linear amplitudes of power spectra may be extracted in cross-correlation tomography studies, by parametrizing galaxy cross-spectra with another tracer $a$ (including galaxies) as:
  \begin{equation}\nonumber
    P_{ga}(k,z)=b_gb_aP_{\mm\mm}(k,z)+A_{ga}\,\tfrac{k^2}{k_0^2}P_{\mm\mm}(k,z)+N_{ga},
  \end{equation}
  where $b_g$ is the linear galaxy bias, $b_a$ is the equivalent amplitude relating tracer $a$ and the matter overdensity at the linear level, on large scales, and $A_{ga}$ and $N_{ga}$ are free parameters that absorb the impact of non-linearity and stochasticity in the bias relation, with $k_0$ being an arbitrary pivot scale. In our case, and in order to follow the modelling choices in Ref.~\cite{Tutusaus:2022cab}, we will parametrize the galaxy--matter and galaxy--galaxy power spectra as:
\begingroup\tightmath
\begin{align}\nonumber
  &P_{g\mm}(k,z)=b_g\sigma_8^2(z)\,\mathcal{P}_{\mm\mm}(k,z)+A_{g\mm}\tfrac{k^2}{k_0^2}\mathcal{P}_{\mm\mm}(k,z)+N_{g\mm},\\
  &P_{gg}(k,z)=b_g^2\sigma_8^2(z)\,\mathcal{P}_{\mm\mm}(k,z)+A_{gg}\tfrac{k^2}{k_0^2}\mathcal{P}_{\mm\mm}(k,z)+N_{gg},
\end{align}
\endgroup
  where
  \begin{equation}
  {\cal P}_{\mm\mm}(k,z)\equiv \frac{P_{\mm\mm}(k,z)}{\sigma_8^2(z)} = \frac{B(k,z)}{B(k,z_\ast)}{\cal{P}}_{\mm\mm}(k,z_\ast). \label{eq:Pmm}
   \end{equation}
  We see that our expressions for the galaxy--matter and galaxy--galaxy power spectra depend on the shape of the matter spectrum only at some initial redshift $z_\ast$ during the matter-dominated epoch, which we assume to be well described by GR. At lower redshift, a remaining assumption of GR enters through the non-linear boost $B(k,z)$, which is difficult to incorporate in a model-independent way. As argued in Refs.~\cite{Tutusaus:2023aux, Rosatello:2026znt}, assuming a GR boost cannot lead to false imprints of modified gravity. In this work, we include the non-linear bias parameters $A_{gg}$, $A_{g\mm}$, $N_{gg}$, $N_{g\mm}$ to ensure the robustness of our analysis against the non-linear modelling assumptions. Concretely, Ref.~\cite{Maleubre:2025cbk} showed that these parameters can absorb general non-linear, small-scale galaxy biasing, as well as baryonic effects, and even, to some extent, the difference between the linear and non-linear power spectra.

  We can combine this with Eqs.~\eqref{eq:clgm} and~\eqref{eq:clgg} in order to extract measurements of $J(z)$ at the redshifts of the galaxy samples analyzed. A key assumption in this case is that the redshift distributions are narrow in relation to the typical scale of variation of the functions we wish to reconstruct (i.e.~combinations of $J(z)$, $\sigma_8(z)$, and the linear bias $b(z)$). In this case, $J(z)$ may be simply evaluated at the median redshift of the sample, $z_i$, and pulled out of the Limber integral. Combining these approximations, we may write $C_\ell^{g\kappa}$ and $C_\ell^{gg}$ as
  \begin{align}\label{eq:Clgk}
    &C_\ell^{g\kappa}=\hat{b}_i\hat{J}_iC_\ell^{\mm\mm,g\kappa}+A_{g\mm}C_\ell^{\mm\mm k^2,g\kappa}+N_{g\mm},\\\label{eq:Clgg}
    &C_\ell^{gg}=\hat{b}_i^2C_\ell^{\mm\mm,gg}+A_{gg}C_\ell^{\mm\mm k^2,gg}+N_{gg},
  \end{align}
  where we have defined the angular power spectrum templates:
  \begin{align}\label{eq:tlmm}
    C_\ell^{\mm\mm,ab}&\equiv\int\frac{\mathrm d\chi}{\chi^2}q_a(\chi)q_b(\chi)\,{\cal P}_{\mm\mm}(k_\ell,z),\\\label{eq:tlmmk2}
    C_\ell^{\mm\mm k^2,ab}&\equiv\int\frac{\mathrm d\chi}{\chi^2}q_a(\chi)q_b(\chi)\left(\tfrac{k_\ell}{k_0}\right)^2{\cal P}_{\mm\mm}(k_\ell,z), 
  \end{align}
  and, following the convention in Ref.~\cite{Tutusaus:2022cab}, we have introduced the quantities
  \begin{equation}\label{eq:jhat}
    \hat{J}_i\equiv J(z_i)\frac{\sigma_8(z_i)}{D_1(z_i)}\,,\qquad \hat{b}_i=b_g(z_i)\sigma_8(z_i).
  \end{equation}

\section{Data}\label{sec:data}
  \begin{figure}
    \centering
    \includegraphics[width=0.49\textwidth]{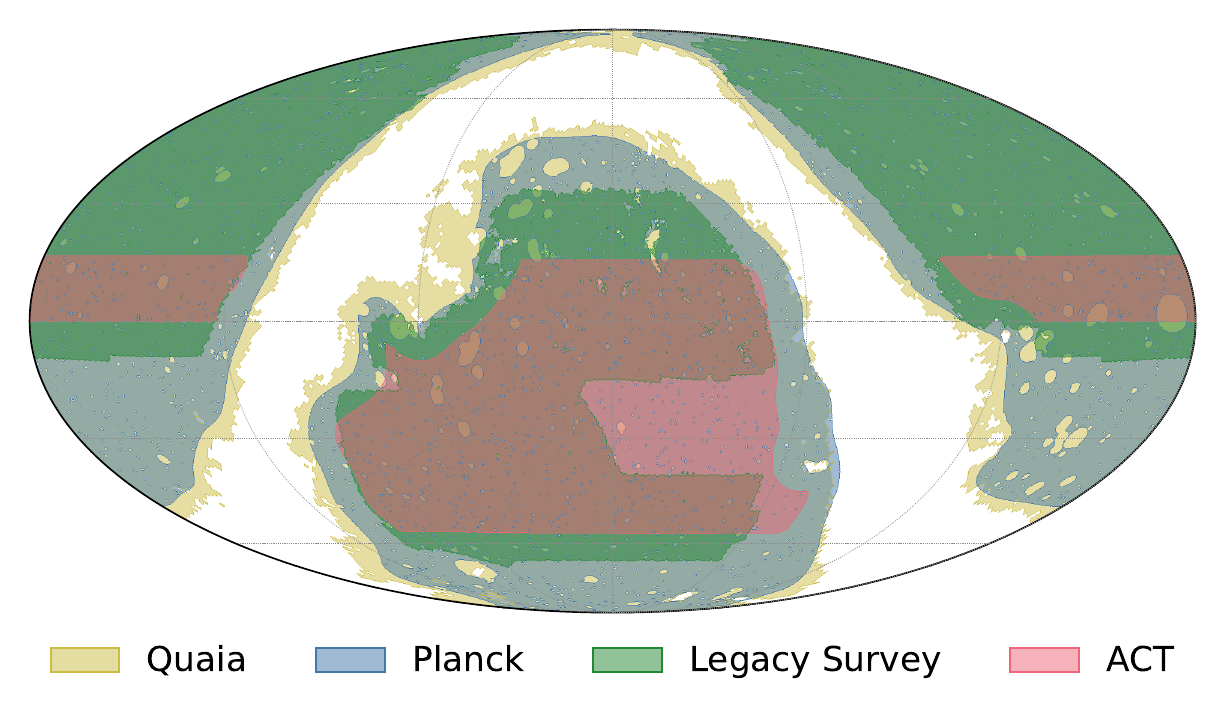}
    \includegraphics[width=0.49\textwidth]{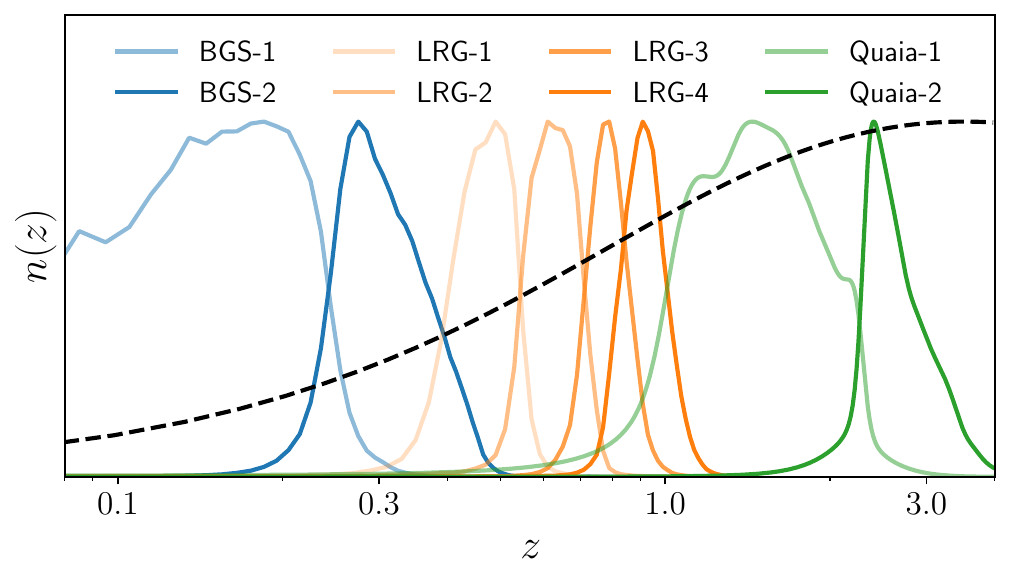}
    \caption{{\sl Top:} sky footprints of the datasets used here. {\sl Bottom:} Redshift distributions of the 8 galaxy samples analyzed here, normalized to the same amplitude. For comparison we show also the shape of the CMB lensing kernel (dashed black).}
    \label{fig:dndz}
  \end{figure}
  \begin{table*}
    \caption{Effective redshifts and magnification bias as well as scale cuts used for the 8 different redshift bins.}
    \label{tab:bins}
    \centering
    \renewcommand{\arraystretch}{1.5}
    \begin{tabular}{c|cccccccc}
       % & \multicolumn{4}{c}{$C_\ell^{}$}
        & ~BGS 1~ & ~BGS 2~ & ~LRG 1~ & ~LRG 2~ & ~LRG 3~ & ~LRG 4~ & ~Quaia 1~ & ~Quaia 2~ \\ \hline \hline
        $z_{\rm eff}$ & 0.16 & 0.32 & 0.47 & 0.63 & 0.79 & 0.92 & 1.59 & 2.71 \\ 
        %$b_g$ & 1.17 & 1.26 & 1.85 & 2.02 & 2.15 & 2.23 & 2.71 & 3.00 \\
        $\alpha$ & 2.03 & 2.00 & 2.43 & 2.61 & 2.43 & 2.47 & 0.97 & 1.05 \\
        $\ell_{\rm max}(k_{\rm max} = 0.15\,\rm{Mpc}^{-1})$ & 103 & 197 & 278 & 356 & 427 & 480 & 697 & 931 \\ 
        $\ell_{\rm max}(k_{\rm max} = 0.3\,\rm{Mpc}^{-1})$ & 205 & 394 & 556 & 712 & 854 & 960 & 1395 & 1863
    \end{tabular}
  \end{table*}
  Our analysis is based on the auto-correlation of galaxies in eight redshift bins covering the range $0\leq z \lesssim3$, as well as their cross-correlation with maps of the CMB lensing convergence. The top panel of Fig.~\ref{fig:dndz} shows the sky footprints of these datasets, while the bottom panel shows the redshift distributions of the galaxy samples used.

  \subsection{Galaxy surveys}\label{ssec:data.gal}
    At low redshifts ($z\lesssim1$) we use photometric galaxy samples from the Legacy Survey \cite{1804.08657}, combining both luminous red galaxies (LRGs, \cite{2309.06443}) and the so-called Bright Galaxy Sample (BGS, \cite{2208.08512}). At high redshifts ($z\gtrsim 1$) we use quasars from the {\sl Gaia}-{\sl unWISE} quasar sample {\sl Quaia}~\cite{2306.17749}. Table \ref{tab:bins} lists important information about each of these samples.

    The photometric BGS sample is based on the selection used in the cross-correlation analyses of Refs.~\cite{2407.04795,2503.24385}. We divide the sample into two redshift bins, with photometric redshifts in the range $0.05\leq z<0.25$, and $0.25\leq z\leq0.45$, respectively. The redshift distributions of both samples were estimated using the spectroscopic redshifts of the Dark Energy Spectroscopic Instrument (DESI) Data Release~1 (DR1) BGS sample \cite{2208.08512}, which provides almost total completeness. The survey mask is estimated from the public random catalogues. As described in Ref.~\cite{2407.04795}, there is no evidence of large-scale systematics in the clustering of this sample on scales $\ell\gtrsim10$, and thus we do not apply any systematic correction to the galaxy overdensity maps. 

    The photometric LRG sample used here is described in Ref.~\cite{2309.06443}, and has been used in past cross-correlation analyses \cite{2111.09898,2407.04607,2507.07968,2510.17796,2603.04269}. The sample is divided into four redshift bins covering the range $0.4\lesssim z\lesssim1$, as done in past analyses. As in the case of the BGS, the redshift distribution in each bin was estimated using the spectroscopic DESI DR1 LRG sample. Weights to correct for systematic contamination were applied to the random catalogue, as done in Ref.~\cite{2407.04607}. The sky mask was also constructed from these randoms.

    We cover the range $z\gtrsim1$ using the two highest redshift bins of the {\sl Quaia} sample described in Ref.~\cite{2402.05761}, centered at $z_{\rm eff}=1.59$ and $z_{\rm eff}=2.71$. The selection function used to construct the galaxy overdensity map and its mask was calculated as described in Ref.~\cite{2306.17749} for each redshift bin. The redshift distribution of both bins was calculated by stacking the probability densities of each source in the sample. This was found to provide a sufficiently accurate estimate in Refs.~\cite{2306.17748,2402.05761}. No significant sky contamination was found in the sample above $\ell\simeq20$ in Refs.~\cite{2410.24134,2504.20992}. We use this as a large-scale cut, and forego any further treatment for systematics.

  \subsection{CMB lensing}\label{ssec:data.kappa}
    We use maps of the CMB lensing convergence produced by the \planck and Atacama Cosmology Telescope (ACT) collaborations.
    
    Our fiducial map is the Generalised Minimum Variance (GMV) lensing map constructed from the PR4 data, generated through the {\tt NPIPE} pipeline \cite{2206.07773}. To test for contamination from extra-galactic foregrounds we also used the source-hardened version of the same GMV map, which nulls out any unclustered point source-like component. This map, which we will label ``GMV-sh'' here, is largely free of contamination from the Cosmic Infrared Background, Sunyaev-Zel'dovich, and radio point sources.

    We also use the publicly available convergence map from the sixth data release (DR6) of ACT \cite{2304.05203}. Specifically we use the baseline lensing map, constructed from a nearly optimal combination of temperature and polarization data, with contamination from extra-galactic foregrounds mitigated via profile hardening. Although ACT covers a smaller fraction of the sky than \planck, this map allows us to test the robustness of our results against potential systematics in the larger angular scales probed by \planck, as well as the specific analysis choices made by each experiment.

    All lensing maps are processed in a similar manner: the angular multipoles of the convergence field are first low-pass filtered, nulling all multipoles with $\ell>3N_{\rm side}-1$, before transforming them into a real-space map through an inverse spherical harmonic transform, using the \hpix pixelization scheme with resolution $N_{\rm side}=1024$ \cite{Gorski:2004by,zonca}. The analysis masks provided with these maps were also downgraded to the same common resolution. We correct the normalization of all CMB lensing cross-correlations, caused by the impact of filtering and masking in CMB lensing reconstruction, through the so-called Monte-Carlo correction described in Refs.~\cite{2309.05659,2407.04607}. To do so, we estimate a transfer function as the ratio between the average cross-power spectra of reconstructed CMB lensing maps with signals masked on the same patch as our galaxy data, and the same cross-spectra estimated using the input CMB lensing maps (see Appendix~C of Ref.~\cite{2407.04607} for details). For this we employed the 480 (400) simulations available for the \planck (ACT) maps.

\section{Methods}\label{sec:methods}
  \subsection{Power spectra and covariances}\label{ssec:methods.cls}
    All power spectra were estimated using the pseudo-$C_\ell$ approach \cite{astro-ph/0105302} as implemented in {\tt NaMaster} \cite{1809.09603, NaMasterGitHub}. Maps of the CMB lensing convergence and galaxy overdensity were generated using the HEALPix pixelization scheme with resolution $N_{\rm side}=1024$. The construction of galaxy overdensity maps and the estimation of the shot-noise contribution to their auto-correlation were carried out as described in Ref.~\cite{1912.08209}. CMB $\kappa$ maps were generated as described in Section~\ref{ssec:data.kappa}. Power spectra were binned into bandpowers with a constant width $\Delta\ell=30$ in the range $0\leq\ell\leq240$, and logarithmically at higher $\ell$ with $\Delta\log_{10}\ell=0.055$.

    Covariance matrices were estimated under the improved Narrow Kernel Approximation of Refs.~\cite{1906.11765,2010.09717}, using the measured pseudo-$C_\ell$s as input, which ensures that all cross-survey correlations are automatically taken into account. Within the range of scales used here, non-Gaussian corrections to the covariance are negligible.

  \subsection{Parameter inference}\label{ssec:methods.par}
    \subsubsection{Likelihood}\label{sssec:methods.par.like}
      For our data analysis, we use the \texttt{CosmoSIS}~\cite{Zuntz:2014csq} software, interfaced with the \texttt{Nautilus} sampler~\cite{nautilus}. For fast predictions of the linear and non-linear matter power spectra, \texttt{CosmoSIS} is interfaced with the emulator \texttt{HMcode2020emu}, trained on \texttt{HMcode2020}~\cite{Mead:2020vgs} using \texttt{CosmoPower}~\cite{SpurioMancini2022, Tsedrik2024}. For the impact of baryonic feedback on the non-linear power spectra, we apply the default value of $\log_{10}T_{\rm AGN} = 7.7$ for the AGN feedback temperature parameter. To include the parameters $\hatJ_i$ and $\hatb_i$, we make use of the \texttt{CosmoSIS} modules developed for the analysis in Ref.~\cite{Tutusaus:2023aux} and publicly available on GitHub~\cite{CosmoSISWeylGitHub}. Since the analysis in Ref.~\cite{Tutusaus:2023aux} used galaxy-galaxy lensing, we add appropriate modifications to the custom modules for the use of the cross correlation between galaxies and CMB lensing. As in Ref.~\cite{Tutusaus:2023aux}, we include the effects of redshift-space distortion and magnification by treating them as in GR, assuming that any modified gravity corrections on these subdominant effects can be neglected. The values applied for the magnification bias are listed in Table~\ref{tab:bins}. We compute exact galaxy clustering spectra on large scales, $\ell\leq 200$, and use the Limber approximation otherwise. 
      
      We further add custom modules that multiply effective power spectra with $(k/k_0)^2$, to account for the non-linear terms proportional to $A_{gg}$ and $A_{g\mm}$. We choose $k_0=0.15\,\rm{Mpc}^{-1}$ as pivot scale, roughly corresponding to the scale where the non-linear bias terms become relevant. All of our custom modules and configuration files, including the marginalized likelihood described below, can be found in the GitHub repository~\cite{CosmoSISWeyl_CMBLensing_GitHub}.

    \subsubsection{Marginalization over linear parameters}\label{sssec:methods.par.marg}
      The flexible bias model used here introduces six parameters for each redshift bin analyzed ($\hat{J}_i$, $\hat{b}_i$, $N_{gg}$, $N_{g\mm}$, $A_{gg}$, $A_{g\mm}$). As noted in Section~\ref{sssec:methods.par.scuts}, we will also consider a simpler model, setting $A_{gg}=A_{g\mm}=0$ with more conservative scale cuts. In any case, the number of nuisance parameters can become quite large, making a brute-force marginalization over all of them numerically challenging, even using Monte-Carlo methods. Fortunately, from Eqs.~\eqref{eq:Clgk} and~\eqref{eq:Clgg} we see that our model depends linearly on the nuisance parameters $N_{gg}$, $A_{gg}$, $N_{g\mm}$ and $A_{g\mm}$, which allows us to marginalize over them analytically. More precisely, these equations allow us to write our theory vector as 
      \begin{equation}
        \mathbf{t}=\mathbf{t}_0+\mathbf{T}\mathbf{a}\,,
      \end{equation}
      where $\mathbf{a}$ is a $(4n_{\rm bin})$-dimensional vector containing the amplitudes of all nuisance parameters for the $n_{\rm bin}$ redshift bins, and template matrix $\mathbf{T}$ containing the power spectrum templates in Eqs.~\eqref{eq:tlmm} and \eqref{eq:tlmmk2} for each bin and cross-correlation.
      
      We can then proceed as described in Refs.~\cite{2301.11978,2301.11895}. Assuming a Gaussian likelihood with covariance $\mathbf{C}$, the likelihood for the observed data vector $\mathbf{d}$ is
      \begin{equation}
        \mathcal{L}(\mathbf d\vert \boldsymbol{\theta},\mathbf{a})
        \propto
        \exp\left[
        -\frac{1}{2}
        (\mathbf{r}-\mathbf{T}\mathbf{a})^T
        \mathbf{C}^{-1}
        (\mathbf{r}-\mathbf{T}\mathbf{a})
        \right],
      \end{equation}
      where $\mathbf{r}=\mathbf{d}-\mathbf{t}_0$ and $\boldsymbol{\theta}$ denotes the physical parameters, in our case $\hat{b}_i$ and $\hat{J}_i$ in each bin along with the cosmological parameters, $(\Omega_\mm, h, \Omega_b, n_s, A_s)$. For flat, unbounded priors, the marginalized likelihood is obtained by integrating over $\mathbf{a}$. The result is:
      \begin{equation}\label{eq:Lmarg1}
        -2\ln\mathcal{L}_{\mathrm{marg}}
        =\mathbf{r}^T\mathbf{C}^{-1}\mathbf{r}
        -\mathbf{q}^T\mathbf{F}^{-1}\mathbf{q}+\ln\det\mathbf{F}+K,
      \end{equation}
      where 
      \begin{equation}
        \mathbf{F}=\mathbf{T}^T\mathbf{C}^{-1}\mathbf{T},
        \qquad
        \mathbf{q}=\mathbf{T}^T\mathbf{C}^{-1}\mathbf{r},
      \end{equation}
      and $K$ is an arbitrary normalization constant. Eq.~\eqref{eq:Lmarg1} may be simplified further making use of the Woodbury matrix identity, leaving it in an attractive form:
      \begin{equation}\label{eq:Lmarg}
        -2\ln\mathcal{L}_{\rm marg}={\bf r}^T\tilde{\bf C}^{-1}{\bf r}+\ln\det{\bf F}+K,
      \end{equation}
      where the marginalized covariance $\tilde{\bf C}$ is
      \begin{equation}
        \tilde{\bf C}=\lim_{\xi\rightarrow\infty}({\bf C}+\xi{\bf T}{\bf T}^T).
      \end{equation}
      In the formalism of Ref.~\cite{2301.11895}, the first and second terms in Eq. \eqref{eq:Lmarg} are the ``profile'' and ``Laplace'' terms. The latter, which does not depend on the data ${\bf d}$, incorporates the volume effects associated with marginalizing over the linear nuisance parameters. We keep this contribution in our analysis to account for the dependence on the physical parameters $\boldsymbol{\theta}$ of the power spectrum templates.

      It is easy to incorporate Gaussian priors in this formalism. Let ${\bf a}_0$ and ${\bf P}$ be the prior mean and their precision matrix (i.e.~inverse covariance), respectively. Eq.~\eqref{eq:Lmarg} can then be applied as is after redefining ${\bf r}$, ${\bf F}$, and $\tilde{\bf C}$ as follows:
      \begin{align}
        &{\bf r}={\bf d}-{\bf t}_0-{\bf T}{\bf a}_0,\\
        &{\bf F}={\bf T}^T{\bf C}^{-1}{\bf T}+{\bf P},\\
        &\tilde{\bf C}={\bf C}+{\bf T}{\bf P}^{-1}{\bf T}^T.
      \end{align}

      We implement the marginalization procedure in our custom \texttt{CosmoSIS} modules. At each likelihood evaluation, we compute the scale-dependent templates $C_\ell^{{\rm mm}k^2,gg}$ and $C_\ell^{{\rm mm}k^2,g\kappa}$ by multiplying the effective power spectra by $(k/k_0)^2$ prior to projection onto angular power spectra. In a modified version of the \texttt{CosmoSIS} \texttt{SACC} likelihood, these templates are interpolated from the multipole grid of the theoretical predictions to the multipoles of the observed data points, using the existing interpolation routines of the \texttt{SACC} likelihood. Together with the precomputed scale-independent templates associated with $N_{ab}$, they are assembled into the matrix ${\bf T}$ following the ordering of the observed data vector. The standard Gaussian $\chi^2$ calculation is then replaced by the analytically marginalized expression derived above. We provide two versions of the modified \texttt{SACC} likelihood, one without priors on nuisance parameters (corresponding to marginalization over the whole real line) and one where Gaussian prior means and standard deviations are read from a separate configuration file. We find no significant difference in resulting posteriors between these two versions. 

    \subsubsection{Scale cuts and bias model}\label{sssec:methods.par.scuts}
      As described in Ref.~\cite{Maleubre:2025cbk}, the flexible bias model used here allows one to increase the range of scales included in the analysis at the cost of including additional bias amplitudes in the parametrization. For instance, Ref.~\cite{Maleubre:2025cbk} found that a minimal model consisting of the linear bias term and the white noise amplitudes $N_{ab}$ was able to recover unbiased constraints on the linear amplitude parameters for a broad range of galaxy samples as long as only wavenumbers smaller than $k_{\rm max}=0.15\,{\rm Mpc}^{-1}$ are included in the analysis. This can then be increased to $k_{\rm max}=0.3\,{\rm Mpc}^{-1}$ after including the $A_{ab}$ amplitudes multiplying the $k^2\mathcal{P}_{\mm\mm}(k,z)$ template.
      
      To test the robustness of our results with respect to the choice of scale cuts and the impact of non-linearities, we will therefore consider three different models with associated scale cuts:
      \begin{enumerate}
        \item A {\bf linear} model, including only $N_{gg}$ and $N_{g\mm}$ in addition to the physical parameters, with a scale cut $k_{\rm max}=0.15\,{\rm Mpc}^{-1}$.
        \item A {\bf non-linear} model, including $N_{gg}$, $N_{g\mm}$, $A_{gg}$, and $A_{g\mm}$, with a scale cut $k_{\rm max}=0.3\,{\rm Mpc}^{-1}$.
        \item An {\bf optimistic} model, including only the noise-like terms but extending the scale cut to $k_{\rm max}=0.3\,{\rm Mpc}^{-1}$. Although there is no guarantee that this combination would yield reliable constraints on $\hat{J}$, the deviation with respect to the constraints found with the baseline linear model allows us to get a sense of the impact of non-linear bias on our analysis.
      \end{enumerate}
      In each redshift bin, we then calculate the angular scale cut via $\ell_{\rm max}\equiv \chi(z_{\rm eff})k_{\rm max}$, where $z_{\rm eff}$ is the median redshift of the bin, with resulting values summarized in Table~\ref{tab:bins}.
      
      We also impose a large-scale cut to avoid potential systematics due to sky contamination in the galaxy samples under study. We set this to $\ell_{\rm min}=20$ throughout all bins, as validated in previous analyses \cite{2510.17796}.

\begin{table*}
\caption{Constraints on $\hat{J}_i$ for various CMB convergence maps, as described in Section~\ref{ssec:data.kappa}, and various choices of scale cuts and the modelling of non-linearities, as described in Section~\ref{sssec:methods.par.scuts}. We use a uniform prior, $\mathcal U(0.0,0.7)$, in all bins.}
    \label{tab:Jhat}
    \centering
    \renewcommand{\arraystretch}{1.5}
    \begin{tabular}{c|cccccccc}
       % & \multicolumn{4}{c}{$C_\ell^{}$}
          & BGS 1 & BGS 2 & LRG 1 & LRG 2 & LRG 3 & LRG 4 & Quaia 1 & Quaia 2 \\ \hline \hline

lin., \planck GMV & $0.364^{+0.099}_{-0.100}$ & $0.338^{+0.044}_{-0.046}$ & $0.277^{+0.039}_{-0.039}$ & $0.371^{+0.031}_{-0.030}$ & $0.364^{+0.026}_{-0.026}$ & $0.377^{+0.025}_{-0.025}$ & $0.332^{+0.032}_{-0.028}$ & $0.272^{+0.101}_{-0.068}$ \\

lin., GMV-sh & $0.356^{+0.098}_{-0.102}$ & $0.361^{+0.044}_{-0.045}$ & $0.266^{+0.039}_{-0.040}$ & $0.355^{+0.031}_{-0.031}$ & $0.359^{+0.027}_{-0.026}$ & $0.379^{+0.025}_{-0.025}$ & $0.324^{+0.031}_{-0.028}$ & $0.281^{+0.106}_{-0.069}$ \\

lin., ACT & $0.299^{+0.116}_{-0.110}$ & $0.423^{+0.055}_{-0.056}$ & $0.302^{+0.049}_{-0.048}$ & $0.382^{+0.036}_{-0.037}$ & $0.393^{+0.030}_{-0.030}$ & $0.388^{+0.029}_{-0.028}$ & $0.315^{+0.035}_{-0.034}$ & $0.305^{+0.108}_{-0.075}$ \\

lin., GMV, fixed cos. & $0.364^{+0.099}_{-0.100}$ & $0.336^{+0.045}_{-0.044}$ & $0.276^{+0.039}_{-0.040}$ & $0.369^{+0.030}_{-0.029}$ & $0.362^{+0.026}_{-0.026}$ & $0.375^{+0.025}_{-0.025}$ & $0.330^{+0.030}_{-0.029}$ & $0.269^{+0.099}_{-0.067}$ \\

lin., GMV, $w_0w_a$ & $0.369^{+0.101}_{-0.099}$ & $0.345^{+0.047}_{-0.048}$ & $0.286^{+0.040}_{-0.040}$ & $0.384^{+0.031}_{-0.032}$ & $0.378^{+0.028}_{-0.027}$ & $0.391^{+0.027}_{-0.026}$ & $0.346^{+0.033}_{-0.030}$ & $0.280^{+0.103}_{-0.067}$ \\

\hline

optimistic, \planck GMV & $0.407^{+0.060}_{-0.059}$ & $0.337^{+0.031}_{-0.032}$ & $0.288^{+0.026}_{-0.027}$ & $0.382^{+0.022}_{-0.022}$ & $0.365^{+0.020}_{-0.020}$ & $0.363^{+0.018}_{-0.019}$ & $0.328^{+0.023}_{-0.022}$ & $0.226^{+0.049}_{-0.042}$ \\

\hline
nl., \planck GMV & $0.365^{+0.082}_{-0.084}$ & $0.361^{+0.051}_{-0.052}$ & $0.288^{+0.046}_{-0.047}$ & $0.376^{+0.037}_{-0.036}$ & $0.333^{+0.037}_{-0.038}$ & $0.366^{+0.036}_{-0.035}$ & $0.372^{+0.074}_{-0.062}$ & $0.321^{+0.197}_{-0.142}$ \\

nl., GMV-sh & $0.348^{+0.082}_{-0.086}$ & $0.352^{+0.052}_{-0.053}$ & $0.278^{+0.046}_{-0.046}$ & $0.358^{+0.037}_{-0.037}$ & $0.329^{+0.037}_{-0.037}$ & $0.377^{+0.036}_{-0.035}$ & $0.365^{+0.072}_{-0.060}$ & $0.331^{+0.198}_{-0.145}$ \\

nl., ACT & $0.353^{+0.094}_{-0.098}$ & $0.368^{+0.063}_{-0.063}$ & $0.308^{+0.054}_{-0.054}$ & $0.367^{+0.041}_{-0.042}$ & $0.409^{+0.040}_{-0.042}$ & $0.394^{+0.039}_{-0.039}$ & $0.386^{+0.077}_{-0.067}$ & $0.325^{+0.197}_{-0.144}$ \\

nl., GMV, fixed cos. & $0.364^{+0.085}_{-0.085}$ & $0.362^{+0.052}_{-0.053}$ & $0.289^{+0.045}_{-0.046}$ & $0.378^{+0.036}_{-0.036}$ & $0.333^{+0.037}_{-0.036}$ & $0.364^{+0.035}_{-0.034}$ & $0.377^{+0.068}_{-0.060}$ & $0.334^{+0.195}_{-0.145}$ \\

\hline
GR values (\planck $\Lambda$CDM) & 
$0.313^{+0.007}_{-0.007}$& $0.353^{+0.006}_{-0.006}$ & $0.377^{+0.006}_{-0.006}$ & $0.390^{+0.005}_{-0.005}$ & $0.393^{+0.004}_{-0.004}$ & $0.391^{+0.003}_{-0.003}$ & $0.346^{+0.003}_{-0.003}$ & 
$0.264^{+0.002}_{-0.002}$ 
\end{tabular}
\end{table*}

\section{Results}
\label{sec:results}

\begin{figure}
  \centering
  \includegraphics[width=\columnwidth]{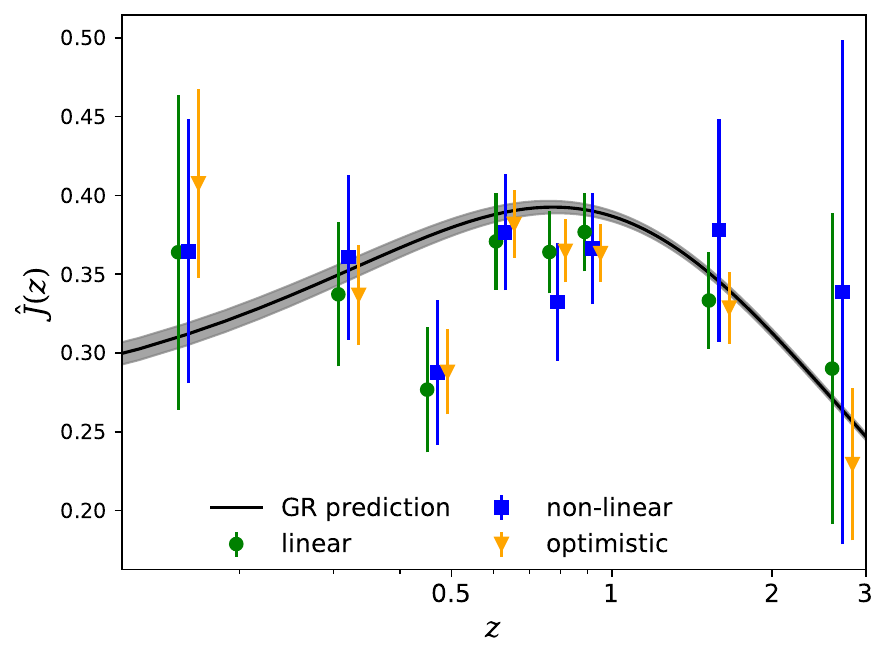}
  \caption{Measurements of $\hat{J}_i$ for the linear ($k_{\rm max}=0.15\,\rm{Mpc}^{-1}$) and non-linear ($k_{\rm max}=0.3\,\rm{Mpc}^{-1}$) model compared to the GR prediction using \planck~2018 cosmological parameters. We also add results for an optimistic scenario ($k_{\rm max}=0.3\,\rm{Mpc}^{-1}$, no $A_{gg}$ or $A_{g\mm}$ nuisance parameters). In all three cases, we use our baseline CMB (\planck GMV) lensing map. 
  }
  \label{fig:Jhat_measurement}
\end{figure}

\begin{figure*}
    \centering
    \includegraphics[width=0.95\textwidth]{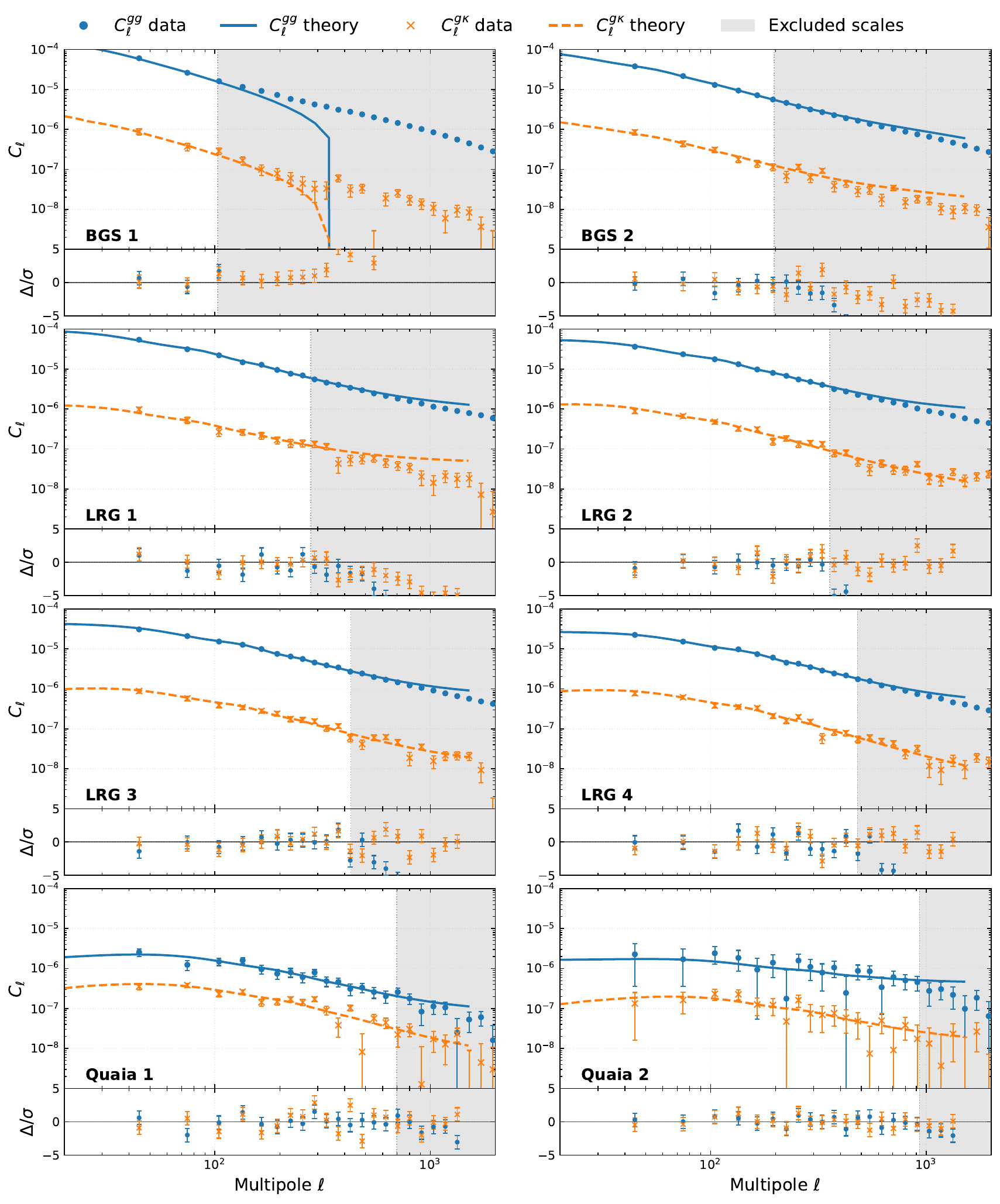}
    \caption{Power spectrum measurements (galaxy auto-correlation in blue, cross-correlation with the \planck GMV convergence map in orange) for the eight redshift bins studied here (see Fig.~\ref{fig:dndz}). The lines show the best-fit theory predictions within the baseline linear model used here, while the gray bands mark the corresponding scale cuts adopted.}
    \label{fig:Cl_data_theory}
\end{figure*}

  \subsection{Fiducial measurements of $\hat{J}$}
    Applying the methodology described in Section~\ref{ssec:methods.par} to the galaxy auto-correlations and their cross-correlations with CMB lensing for the galaxy samples described in Section~\ref{ssec:data.gal}, we obtain tomographic measurements of~$\hat{J}$.

    Fig.~\ref{fig:Jhat_measurement} shows these measurements compared with the theory prediction from $\Lambda$CDM using the \planck~2018 cosmological parameters. Results are shown for the linear, non-linear, and optimistic models described in Section~\ref{sssec:methods.par.scuts}. The measurements derived from the linear model (which we adopt as baseline here) and the more conservative non-linear parametrization are compatible and in reasonably good agreement. Except for the first redshift bin, the uncertainties obtained with the non-linear model are consistently larger than the linear one. This is to be expected, given the additional nuisance parameters $A_{gg}$, $A_{g{\rm m}}$ used to marginalize over non-linear, scale-dependent clustering. Although the more lenient scale cut adopted in the non-linear model ($k_{\rm max}=0.3\,{\rm Mpc}^{-1}$ instead of $0.15\,{\rm Mpc}^{-1}$ for the linear case) allows it to use more data on small scales, the measurement uncertainties on these scales are affected by shot noise, limiting their ability to constrain these additional parameters. 
    
    As a robustness test, we also include results for the optimistic scenario, combining the simple parametrization linear model with the more permissive scale cut of the non-linear approach. As expected, error bars decrease  compared to both the linear and non-linear analyses, while the results are largely compatible (i.e.~within $0.5\sigma$) with the baseline linear results. These constraints must be treated with caution, however. As shown in Ref.~\cite{Maleubre:2025cbk}, without the inclusion of the additional nuisance parameters results may not be robust at these scales, and the small-scale clustering properties of the galaxy sample under study may bias the estimated value of $\hat{J}$.

    Fig.~\ref{fig:Jhat_measurement} also shows that, in all cases of the analysis, our measurements are largely in agreement with the GR prediction within $\sim1\sigma$. An exception is the first LRG bin at redshift $z_{\rm eff}=0.47$, where the measurements remain slightly below the GR prediction at the level of $2.5\sigma$ for our linear baseline analysis. Similar results have been observed in the literature, where other analyses have consistently recovered anomalously low clustering amplitudes for this sample \cite{2111.09898,2407.04607,2507.07968,2510.17796}. A similar result was also found in Refs.~\cite{Tutusaus:2023aux,Rosatello:2026znt} using DES Year~3 galaxy clustering and galaxy-galaxy lensing data. While their analysis shows a particularly low $\hat{J}$ in the second DES {\sc MagLim} bin, also at $z_{\rm eff}=0.47$, the evidence of a low $\hat{J}$ extended over a broader redshift range -- a feature that we do not recover with the calibrated bias model employed here. 

    We summarize our measurements of $\hat{J}_i$ in Table~\ref{tab:Jhat}. Further information (Table~\ref{tab:bhat} for results for $\hat{b}_i$, Table~\ref{tab:cosmo_params} for cosmological parameters including prior choices), can be found in Appendix~\ref{app:add}. Results for our baseline linear analysis, including the full covariance, can be found in the GitHub repository~\cite{CosmoSISWeyl_CMBLensing_GitHub}. Fig.~\ref{fig:Cl_data_theory} shows the power spectrum measurements in all redshift bins together with their best-fit theoretical predictions for our fiducial analysis. The baseline linear model provides a good fit to the data within its validated scale cuts (marked by the gray vertical bands).

  \subsection{Robustness tests}
    \begin{figure}
      \centering
      \includegraphics[width=\columnwidth]{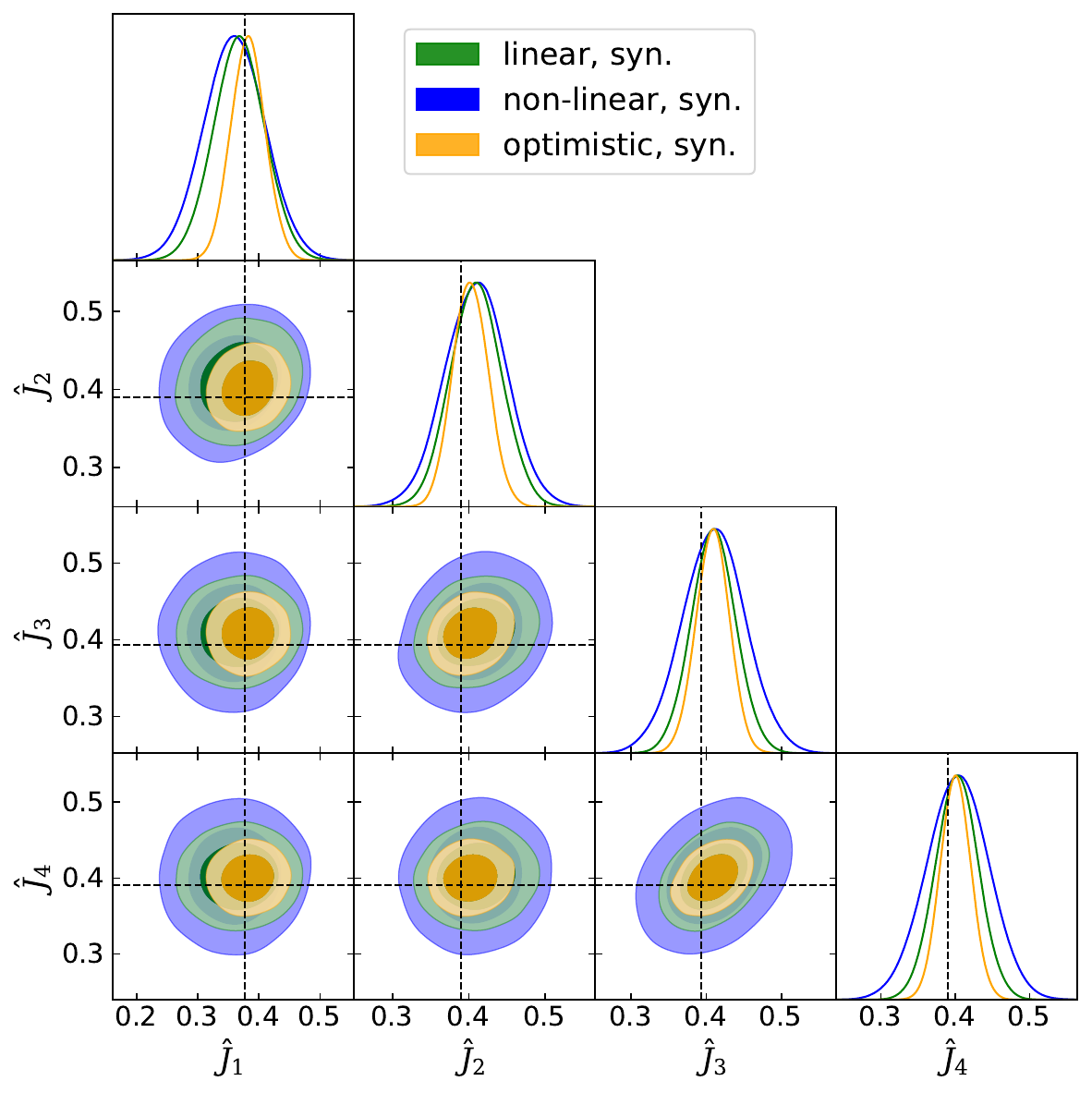}
      \caption{Constraints on $\hat{J}$ obtained from the synthetic data based on the {\sc Abacus} simulation for the 4 LRG bins. Results are shown for the linear, non-linear, and optimistic models, and compared against the true values of $\hat{J}$ for the simulation (dashed lines).}\label{fig:triangle_Jhat_syn}
    \end{figure}

    \subsubsection{Synthetic data}
      The bias parametrization used here was shown in Ref.~\cite{Maleubre:2025cbk} to yield unbiased measurements of the linear clustering amplitude in tomographic analyses for a wide range of galaxy samples. The populations studied in Ref.~\cite{Maleubre:2025cbk} were similar to flux-limited samples, which approximate well the BGS and Quaia catalogues, but not necessarily the LRG sample, which includes a non-trivial selection in color. Furthermore, it is also important to test the validity of the method employed here in synthetic data that reproduces the additional observational effects present in the real data (e.g.~similar sky coverage, radial projection effects in angular clustering, evolution of clustering properties within the redshift bin). 
      
      To do so, we repeat our analysis on a synthetic version of the LRG auto- and cross-correlations. Specifically, we make use of the LRG catalogues generated from the \textsc{AbacusSummit} suite of cosmological $N$-body simulations \citep{2021MNRAS.508.4017M}, run with the high-accuracy, GPU-optimized code \textsc{Abacus} \citep{2019MNRAS.485.3370G,2021MNRAS.508..575G} in the \planck 2018 cosmology. We use the halo light-cone catalogues \citep{2110.11413} of the \texttt{huge} box, which is $7.5\,{\rm Gpc}\,h^{-1}$ on a side and contains $8640^3$ particles of mass $5.7\times10^{10}\,h^{-1}M_\odot$. These halos are populated with galaxies using \texttt{AbacusHOD}, with best-fit HOD parameters for DESI LRGs \citep{2306.06314} interpolated in redshift, so that the mock reproduces the clustering of the photometric LRG sample described in Section~\ref{ssec:data.gal} over $0.3<z<1.1$. Each galaxy is given a Gaussian photometric-redshift error $\sigma_z = 0.024(1+z)$, binned with the same tomographic bin edges as the data, and randomly downsampled to match the observed number density in each bin. We also build a matching full-sky CMB lensing convergence map by projecting the $\sim$1000 light-cone density shells between $z=0.1$ and $2.3$ onto \texttt{HEALPix} maps at $N_{\rm side}=16384$, using the Born approximation with sources at $z_\mathrm{CMB}=1089.3$. 
      It is worth noting that the simulated data did not include the impact of lensing magnification, and therefore we also omit that effect in this analysis. We combine the synthetic angular power spectra measurements with the covariance matrix of the real data analyzed here, in order to quantify any potential parameter bias in terms of the achieved statistical uncertainties.

      Fig.~\ref{fig:triangle_Jhat_syn} presents the constraints on $\hat{J}$ extracted from the simulated data vector under the three bias models considered here (see Section \ref{sssec:methods.par.scuts}), together with the true value of $\hat{J}$ at the central redshift of each bin according to the cosmology of the \textsc{Abacus} simulation. The constraints obtained from all three bias models are in good agreement (within $\sim0.5\sigma$) with the true value of $\hat{J}$. Note that the simulated data vector contains significantly less noise than the real data, as the simulated maps cover a larger sky area, and the simulated CMB lensing convergence map contains no reconstruction noise. Therefore, deviations with respect to the true parameters are expected to be smaller than allowed by the data uncertainties. Importantly, we find that the linear and non-linear models recover constraints on $\hat{J}$ that are in perfect agreement with one another, showing that both methods measure the same linear contribution to the cross-correlation amplitude. In turn, the optimistic model shows mild deviations with respect to the linear and non-linear measurements, likely caused by a breakdown in the linear model on the smaller scales allowed in this case. Nevertheless, even under these optimistic assumptions, the constraints are in reasonable agreement ($\lesssim0.5\sigma$) with the true $\hat{J}$. The relative size of the statistical uncertainties found in the real data for the different bias models is also reproduced in the synthetic data, showing that the uncertainties are driven by the statistical power spectrum errors, and not by stochastic noise in the data measurements.
    
    \subsubsection{CMB lensing systematics}
      \begin{figure}
        \centering
        \includegraphics[width=\columnwidth]{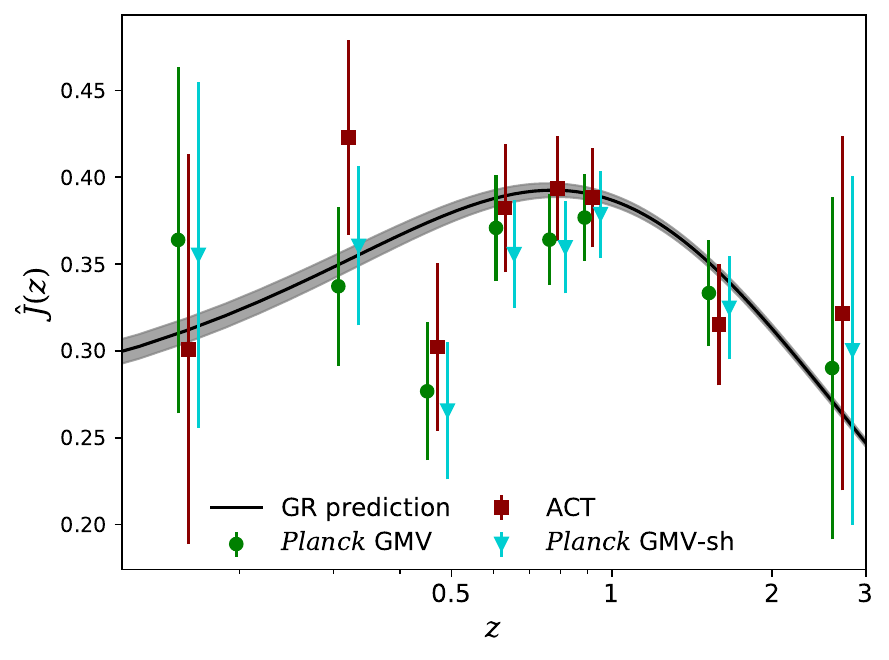}
        \caption{Measurements of $\hat{J}_i$ when using \planck GMV, ACT, and \planck GMV with source hardening (GMV-sh) convergence maps. In all three cases, we use our baseline linear analysis with $k_{\rm max}=0.15\,\rm{Mpc}^{-1}$.}\label{fig:Jhat_measurement_sh_ACT}
      \end{figure}
      To test the robustness of our measurements to CMB systematics, we repeat our analysis with different convergence maps. In Fig.~\ref{fig:Jhat_measurement_sh_ACT}, in addition to our linear baseline analysis (green), we show results using the ACT convergence map (dark red) as well as the source-hardened ``GMV-sh'' PR4 map (turquoise). We see that source hardening has only a small influence on the measured $\hat{J}_i$ values, with mean values shifting by at most $0.5\sigma$ and virtually unchanged measurement errors. The results obtained with the ACT map are also in good agreement with the fiducial \planck measurements. Although we observe deviations of up to $\sim1\sigma$ (e.g.~in the case of BGS-2), it is worth emphasizing that the ACT and \planck maps cover different sky areas, and the ACT map achieves a significantly higher signal-to-noise ratio per mode at high~$\ell$. Both measurements are thus not as strongly correlated as one might naively expect. We do observe a consistent upward shift in the $\hat{J}$ measurements at intermediate redshift ($0.4\lesssim z\lesssim 1)$, alleviating the tension with respect to the GR prediction in the first LRG bin to the $\sim1.5\sigma$ level. The statistical significance of this trend is difficult to quantify precisely, however.

    \subsubsection{Parameter priors and background expansion}
      It is also worth testing the robustness of our $\hat{J}_i$ measurements against the priors chosen for cosmological parameters. For instance, while the dependence on the scalar amplitude $A_s$ cancels out in the ratio $P_{\rm mm}(k,z)/\sigma_8^2(z)$ (see Eq.~\ref{eq:Pmm}), it does impact the boost factor $B(k,z)$ which we model as in GR. Indeed, as can be read from Table~\ref{tab:cosmo_params}, the posterior on $A_s$ is fully prior-dominated in the linear case, while the non-linear case shows a mild preference for a lower $A_s$. To confirm that our measurements of $\hat{J}_i$ are not substantially influenced by the prior choice on $A_s$ or other cosmological parameters, we repeat the analysis with all cosmological parameters fixed to the \planck~2018 mean values. As summarized in Table~\ref{tab:Jhat}, the $\hat{J}_i$ measurements are essentially unaffected, with mean values shifting by less than $0.1\sigma$ and error bars shrinking by at most $6\%$. 

      Finally, we test the robustness of our results against the assumed background expansions, allowing for models beyond $\Lambda$CDM. We have chosen a model-independent approach for our analysis, meaning that the function $\hat{J}(z)$ is left free and can generically account for growths beyond GR, provided that the GR matter power spectrum shape is recovered at initial redshift $z_\ast$ during matter domination. However, the assumption of the standard $\Lambda$CDM cosmological model enters through the background expansion, determining the comoving distance $\chi(z)$ and the kernels $q_g(\chi)$ and $q_\kappa(\chi)$. In Ref.~\cite{Rosatello:2026znt}, the impact of dynamical dark energy on measurements of $\hat{J}_i$ was extensively tested by combining DES galaxy clustering and galaxy-galaxy lensing with data from the CMB, DESI BAO and the Pantheon+ supernovae sample. Their analysis, where the Chevallier-Polarski-Linder (CPL; \cite{Linder:2002et, Chevallier:2000qy})  parameters $w_0$ and $w_a$ were varied, has shown that the $\hat{J}_i$ measurements were only marginally shifted compared to the $\Lambda$CDM analysis. Here, we perform a simpler version of this test, setting the CPL parameters to the fixed values $w_0=-0.838$ and $w_a=-0.62$, corresponding to the mean values obtained from DESI~BAO~DR2 in combination with CMB and Pantheon+ data~
      \cite{DESI:2025zgx}. Repeating our measurements for $\hat{J}_i$ with this background model, we find that results are compatible with the $\Lambda$CDM model, although mean values shift by up to $0.56\sigma$. This shows that, while measurements are not expected to shift significantly between different background expansion models, an extensive analysis varying background parameters will be vital should significant tensions be found in future data sets. 

  \subsection{Interpretation}
    \begin{figure}
      \centering
      \includegraphics[width=\columnwidth]{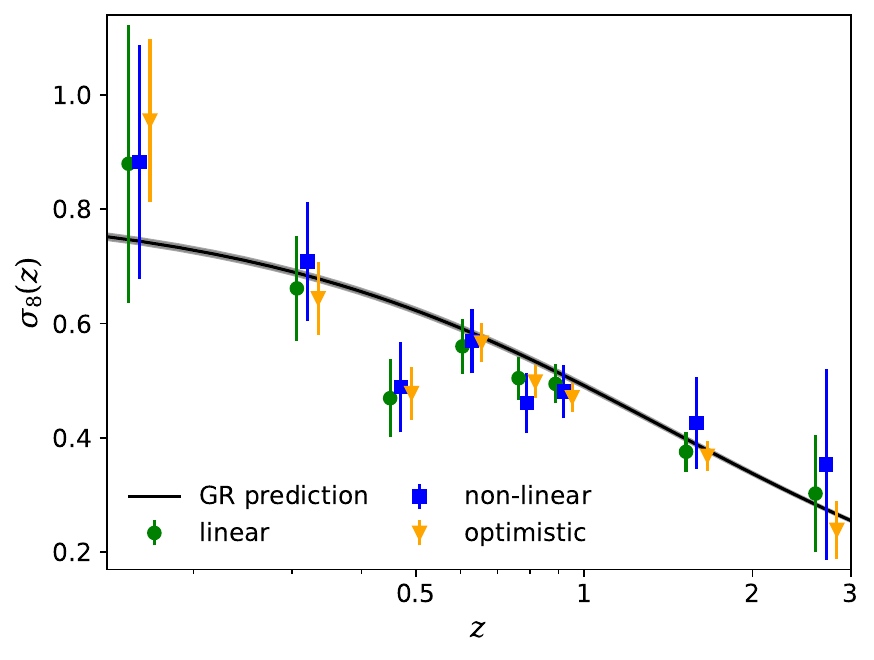}
      \caption{Measurements of $\sigma_8(z_i)$, assuming the GR relation $\sigma_8(z)=\hat{J}(z)/\Omega_{\mm}(z)$, for the same cases as in Fig.~\ref{fig:Jhat_measurement}.}\label{fig:sigma8_measurements}
    \end{figure}
    In our analysis, $\hat{J}(z)$ has been left as a free function, constrained at the effective redshifts of the photometric galaxy bins. A deviation from the GR prediction could thus have various causes, such as a change in the amplitude of matter clustering or a modified relation between matter overdensity and the Weyl potential. To quantify the overall agreement of our constraints with the GR prediction from \planck, we can introduce a phenomenological factor $A_J$ to the GR relation, i.e.\ $\hat{J}(z)=A_J\sigma_8(z)\Omega_\mm(z)$, and fit it to our $\hat{J}_i$ measurements (baseline linear case) using \planck~2018 constraints on $\sigma_{8,0}$ and $\Omega_{\mm,0}$. Using our eight measurements of $\hat{J}_i$ and their covariance, we find $A_J = 0.936\pm 0.041$, in agreement with $A_J=1$ at the $1.6\sigma$ level. The slightly low value for $A_J$ is partially driven by the first LRG bin. Removing it leads to $A_J=0.957\pm 0.042$, further improving the agreement with GR to $1.0\sigma$.  
    
    We can also re-express our constraints on $\hat{J}$ as tomographic measurements of $\sigma_8(z)$, in order to compare them with previous analyses, some of which have found evidence of a low clustering amplitude at low redshifts at varying levels of significance \cite{2105.12108,2111.09898,Tutusaus:2023aux}. For that, we use the GR relation between $\sigma_8$ and $\hat{J}$ and evaluate $\sigma_8(z_i)=\hat{J}(z_i)/\Omega_{\rm m}(z_i)$ at each step of the chain, and show the resulting measurements in Fig.~\ref{fig:sigma8_measurements}. Again, we see that our measurements are in reasonable agreement with the GR prediction, apart from the LRG-1 bin, where we find a stronger deviation at the level of $2.4\sigma$ for the baseline linear model. Like before, we can quantify the overall agreement with \planck by summarizing our constraints into a single parameter $\sigma_{8,0}$ at the current epoch, assuming the $\Lambda$CDM evolution. Using our eight measurements for $\hat{J}_i$ in our baseline linear analysis and $\Omega_{\mm}$ from \planck~2018, this leads to $\sigma_{8,0}=0.760\pm0.033$. This is in agreement with the \planck~2018 value, $\sigma_{8,0}=0.811\pm 0.006$, at the level of $1.5\sigma$. Alternatively, using the $\Omega_\mm$ value at each step of our chain (applying $3\sigma$ \planck priors), we obtain $\sigma_{8,0}=0.762\pm 0.034$, in agreement with the \planck value at the level of $1.4\sigma$. 

   \begin{figure}
     \centering
     \includegraphics[width=\columnwidth]{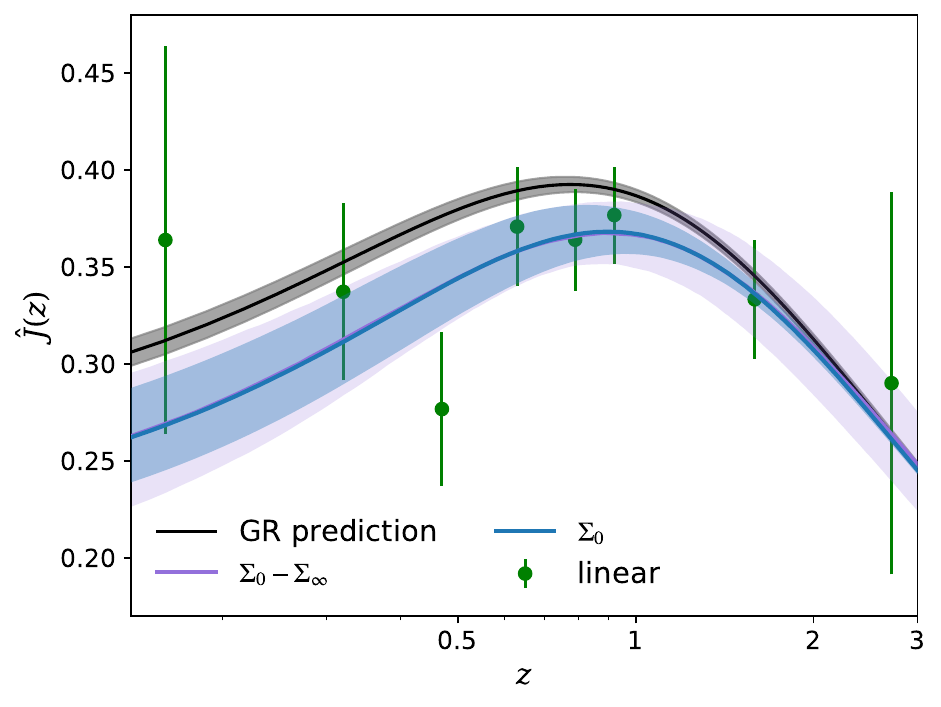}
     \caption{Measurements of $\hat{J}_i$ for our baseline linear analysis (using the \planck GMV lensing map and $k_{\rm max}=0.15\,\rm{Mpc}^{-1}$) along with the GR prediction and best-fit $\Sigma$ modification, using \planck 2018 cosmological parameters.}\label{fig:Sigma}
   \end{figure}

   We can also use our measurements of $\hat{J}_i$ to constrain the phenomenological function $\Sigma(z)$, which alters the relation between the Weyl potential and the matter overdensity $\delta_{\mm}$. In this case, the GR relation for $\hat{J}$ is modified by a factor of $\Sigma(z)$, i.e.~$\hat{J}(z)=\Sigma(z)\Omega_{\mm}(z)\sigma_8(z)$. As described in Ref.~\cite{Tutusaus:2023aux}, the phenomenological function $\mu(z)$ also impacts $\sigma_8(z)$ and thus $\hat{J}(z)$. However, since $\hat{J}(z)$ depends more strongly on $\Sigma(z)$, we assume that $\mu(z)=1$. We further adopt the common assumption that deviations with respect to $\Sigma(z)=1$ grow according to the background dark energy density,
   \begin{equation}
     \Sigma(z)=1+\Sigma_0\frac{\Omega_\Lambda(z)}{\Omega_\Lambda(0)}\,,
   \end{equation}
   linking the emergence of gravity modifications to the accelerated expansion of our Universe. In Fig.~\ref{fig:Sigma}, we show our measurements of $\hat{J}_i$ in the baseline linear case compared to the GR prediction, $\Sigma_0=0$, and the prediction with 
   \begin{equation}
        \Sigma_0=-0.164\pm 0.093 
   \end{equation} 
   obtained by fitting the $\hat{J}_i$ measurements. Our constraints are compatible with zero at the $1.8\sigma$ level, and thus no significant deviation from GR is found. 

   Given the broad range of redshifts covered by our measurements, we may also consider more general parametrizations of the evolution of $\Sigma(z)$, allowing for deviations from GR at earlier times (i.e.~during matter domination).\footnote{In Section~\ref{sec:formalism}, we stated that we would assume that GR would be recovered at the initial redshift during matter domination. However, from Eq.~\eqref{eq:Pmm}, we see that we only need to assume that the shape of the matter power spectrum at initial redshift is as in GR. This does not exclude the $\Sigma_0-\Sigma_\infty$ model considered here.} To do so, we introduce a phenomenological model of the form:
   \begin{equation}
     \Sigma(z)=1+\Sigma_0+(\Sigma_\infty-\Sigma_0)\frac{z}{1+z},
   \end{equation}
   where $\Sigma_\infty$ is the deviation from GR at early times $z\gg1$. This is inspired by the popular CPL parametrization for deviations in the equation of state of dark energy from a cosmological constant. The corresponding prediction for $\hat{J}(z)$ is also shown in Fig.~\ref{fig:Sigma}, corresponding to the constraints
   \begin{equation}
     \Sigma_0=-0.170\pm 0.156\,,\qquad\Sigma_\infty=0.064\pm 0.197\,.
   \end{equation}
   Given that we are now constraining two additional parameters instead of one, constraints on $\Sigma_0$ loosen and are compatible with $\Sigma_0=0$ at only slightly above $1\sigma$. The mean value for $\Sigma_0$ is mildly changed compared to the one-parameter model, and the mean value of $\Sigma_\infty$ is close to zero, leading to the almost identical blue (corresponding to the $\Sigma_0$ model) and purple lines (corresponding to the $\Sigma_0-\Sigma_\infty$ model) in Fig.~\ref{fig:Sigma}. However, since $\Sigma_\infty$ is not well constrained, the purple error bands are larger than the blue ones especially at large redshifts. More precise measurements throughout the whole redshift range are needed to better constrain this two-parameter model.

\section{Conclusion}\label{sec:conclusion}

  We have presented new constraints on the evolution of the Weyl potential, parametrized in terms of $\hat{J}(z)$ (see Eqs. \eqref{eq:tpsi} and \eqref{eq:jhat}) from the cross-correlation of galaxies and CMB lensing over the redshift range $0\leq z\lesssim3$. This complements past work, carried out relying on galaxy lensing data, and restricted to a narrower range of redshifts. Furthermore, our analysis has used a flexible bias model, validated to recover unbiased constraints on the linear amplitude of the Weyl potential in the presence of complex, non-linear clustering of galaxies and matter.
  
  The resulting model-independent constraints on $\hat{J}(z)$ are in overall good agreement with the GR prediction $\hat{J}_{\rm GR}(z)=\Omega_{\mm}(z)\,\sigma_8(z)$. The results are consistent across different bias parametrizations exploiting different scale ranges, and are robust to systematic contaminations in the CMB lensing maps, having repeated our analysis for maps derived from different datasets and using different reconstruction techniques. The largest deviation with respect to GR ($2.5\sigma$) is found at $z\simeq0.5$ for the lowest-redshift LRG sample, in agreement with past analyses. However, the global amplitude of the Weyl potential is constrained at $4\%$ precision, and is compatible with the GR prediction using \planck $\Lambda$CDM cosmological parameters at the $1.6\sigma$ level. Translating our measurements into constraints on $\sigma_8$ today, we obtain $\sigma_8=0.760\pm0.033$, in agreement with \planck at a similar level, but also with past weak lensing measurements that recover lower values for the amplitude of matter fluctuations at late times \cite{2202.07440,2304.00701}.

  These results may be improved upon with more sensitive data from ongoing and future experiments, including Euclid~\cite{Euclid:2024yrr} and the Rubin Observatory \cite{1809.01669} on the galaxy side, and the Simons Observatory on the CMB side \cite{1808.07445}. However, significant improvements can also be made with data that is currently available. Including cosmic shear data as additional lensing sources would reduce the measurement uncertainties, particularly at low redshifts, and enable a valuable consistency test of the final constraints. Including the lensing auto-correlation, both for cosmic shear and CMB lensing, would significantly reduce the uncertainties on $\hat{J}$ (although assumptions about the functional dependence with redshifts may be necessary given the width of the lensing kernels). Moreover, the combination with CMB, BAO and supernovae data would allow us to vary over background parametrizations beyond $\Lambda$CDM, such as $w_0w_a$CDM. An extensive analysis with a broad data set, which allows us to tighten constraints on $\hat{J}$ while ensuring full independence of the background evolution, is left as future work.  

  Further improvements may also be achieved on the modelling side. The flexible bias parametrization used here is largely empirical, and could be replaced by physically-motivated bias expansions, which enforce consistency in the dependence of the galaxy auto- and cross-correlations on specific bias parameters. In particular so-called Hybrid Effective Field Theory approaches have been shown to be robust out to small scales ($k_{\rm max}\simeq0.5\,{\rm Mpc}^{-1}$) \cite{1910.07097,2101.12187,2103.09820}, and might result in improved measurement errors for $\hat{J}$. Future, more sensitive data may also allow us to explore the potential scale dependence of the Weyl potential, promoting $J(z)$ to $J(k,z)$, although extending this to small scales will require further advances in the treatment of non-linear growth in general modified gravity scenarios.

\section*{Acknowledgments}
 
We acknowledge discussions with Isaac Tutusaus and Maria Tsedrik on the \texttt{CosmoSIS} implementation. We thank Sara Maleubre for advice on the treatment of nuisance parameters, Adrien La Posta for advice on the data analysis, and Pedro Ferreira and Emilio Bellini for discussions on parametrizations of modified gravity theories. We are grateful to Alessio Spurio Mancini for thoroughly reading our draft and providing many useful comments. NG acknowledges the support of the Royal Society as a Newton International Fellow (NIF\textbackslash R1\textbackslash 252792). LH is supported
by a Hintze studentship, which is funded through the
Hintze Family Charitable Foundation. DA is supported by the Science and Technology Facilities Council (STFC) under grants with reference UKRI1164 and ST/W000903/1, and acknowledges support from the Beecroft Trust. 

\appendix 

\section{Additional Information} \label{app:add}

In Table~\ref{tab:bhat}, we show the result for $\hat{b}_i$ in various cases of our analysis. We find that the values barely change comparing the GMV, GMV-sh and ACT cases, which is not surprising given that the galaxy clustering maps remain unchanged. Fixing cosmological parameters shifts the $\hat{b}_i$ values by up to $0.5\sigma$, and shifts of up to $2.2\sigma$ appear in case of $w_0w_a$. Overall, constraints on $\hat{b}_i$ are up to 9 times tighter than on $\hat{J}_i$, which may explain why changes in the analysis appear more prominent. Likewise, $\hat{b}_i$ values change by up to $2.2\sigma$ going from the linear to the non-linear case, related to the different scales modelled and the degeneracies with the non-linear nuisance parameters. We note that we do not aim to extract any cosmological information from the $\hat{b}_i$ parameter. While $\hat{b}_i=b_i\sigma_8(z_i)$ depends on $\sigma_8(z_i)$ and deviations in $\sigma_8(z_i)$ could be used to constrain modifications of gravity, the galaxy bias $b_i$ is in practice not well known. 

In Table~\ref{tab:cosmo_params}, we summarize the $3\sigma$ \planck~2018 priors on cosmological parameters applied in our analysis, as well as the posteriors in the linear and non-linear case of our analysis (using \planck GMV convergence maps).

\begin{table*}
\caption{Results for $\hat{b}_i$ in various CMB convergence maps, as described in Section~\ref{ssec:data.kappa}, and various choices of scale cuts and the modelling of non-linearities, as described in Section~\ref{sssec:methods.par.scuts}. We use a uniform prior, $\mathcal U(0.1,2.0)$, in all bins.}
    \label{tab:bhat}
    \centering
    \renewcommand{\arraystretch}{1.5}
    \begin{tabular}{c|cccccccc}
       % & \multicolumn{4}{c}{$C_\ell^{}$}
          & BGS 1 & BGS 2 & LRG 1 & LRG 2 & LRG 3 & LRG 4 & Quaia 1 & Quaia 2 \\ \hline \hline 

lin., \planck GMV & $0.929^{+0.044}_{-0.045}$ & $0.879^{+0.014}_{-0.015}$ & $1.191^{+0.019}_{-0.019}$ & $1.187^{+0.016}_{-0.016}$ & $1.201^{+0.014}_{-0.014}$ & $1.174^{+0.015}_{-0.015}$ & $0.948^{+0.055}_{-0.057}$ & $0.793^{+0.150}_{-0.196}$ \\

lin., GMV-sh & $0.929^{+0.043}_{-0.045}$ & $0.878^{+0.014}_{-0.014}$ & $1.191^{+0.019}_{-0.019}$ & $1.186^{+0.016}_{-0.016}$ & $1.201^{+0.014}_{-0.014}$ & $1.174^{+0.015}_{-0.015}$ & $0.947^{+0.056}_{-0.058}$ & $0.789^{+0.152}_{-0.190}$ \\

lin., ACT & $0.933^{+0.043}_{-0.045}$ & $0.876^{+0.015}_{-0.014}$ & $1.189^{+0.019}_{-0.019}$ & $1.184^{+0.015}_{-0.016}$ & $1.198^{+0.014}_{-0.014}$ & $1.171^{+0.015}_{-0.015}$ & $0.942^{+0.055}_{-0.057}$ & $0.784^{+0.151}_{-0.191}$ \\

lin., GMV, fixed cos. & $0.927^{+0.043}_{-0.045}$ & $0.877^{+0.013}_{-0.013}$ & $1.188^{+0.016}_{-0.015}$ & $1.183^{+0.011}_{-0.012}$ & $1.197^{+0.009}_{-0.009}$ & $1.170^{+0.010}_{-0.010}$ & $0.943^{+0.053}_{-0.055}$ & $0.787^{+0.148}_{-0.192}$ \\

lin., GMV, $w_0w_a$ & $0.932^{+0.043}_{-0.047}$ & $0.887^{+0.014}_{-0.015}$ & $1.210^{+0.019}_{-0.019}$ & $1.211^{+0.017}_{-0.016}$ & $1.232^{+0.015}_{-0.015}$ & $1.206^{+0.016}_{-0.015}$ & $0.975^{+0.057}_{-0.059}$ & $0.807^{+0.157}_{-0.196}$ \\

\hline

optimistic, \planck GMV & $0.853^{+0.013}_{-0.014}$ & $0.888^{+0.008}_{-0.008}$ & $1.210^{+0.011}_{-0.011}$ & $1.214^{+0.010}_{-0.010}$ & $1.225^{+0.010}_{-0.010}$ & $1.198^{+0.010}_{-0.010}$ & $1.004^{+0.040}_{-0.042}$ & $0.982^{+0.103}_{-0.113}$ \\

\hline

nl., \planck GMV & $0.875^{+0.027}_{-0.029}$ & $0.872^{+0.014}_{-0.014}$ & $1.182^{+0.019}_{-0.019}$ & $1.194^{+0.017}_{-0.016}$ & $1.169^{+0.017}_{-0.017}$ & $1.145^{+0.018}_{-0.018}$ & $0.823^{+0.088}_{-0.100}$ & $0.669^{+0.279}_{-0.268}$ \\

nl., GMV-sh & $0.874^{+0.027}_{-0.027}$ & $0.872^{+0.014}_{-0.014}$ & $1.182^{+0.019}_{-0.019}$ & $1.194^{+0.016}_{-0.017}$ & $1.170^{+0.018}_{-0.017}$ & $1.145^{+0.018}_{-0.018}$ & $0.824^{+0.091}_{-0.104}$ & $0.671^{+0.266}_{-0.266}$ \\

nl., ACT & $0.873^{+0.027}_{-0.027}$ & $0.870^{+0.014}_{-0.014}$ & $1.180^{+0.019}_{-0.020}$ & $1.192^{+0.016}_{-0.017}$ & $1.167^{+0.017}_{-0.018}$ & $1.142^{+0.018}_{-0.018}$ & $0.817^{+0.089}_{-0.104}$ & $0.673^{+0.272}_{-0.259}$ \\

nl., GMV, fixed cos. & $0.878^{+0.027}_{-0.028}$ & $0.878^{+0.012}_{-0.013}$ & $1.189^{+0.016}_{-0.016}$ & $1.201^{+0.011}_{-0.012}$ & $1.177^{+0.011}_{-0.011}$ & $1.153^{+0.012}_{-0.012}$ & $0.835^{+0.089}_{-0.098}$ & $0.663^{+0.266}_{-0.262}$ \\

    \end{tabular}
\end{table*}

\begin{table*}
\caption{Results for cosmological parameters in our linear baseline analysis and the non-linear case, using the \planck GMV convergence map. We also list the Gaussian priors used in both cases of the analysis, which are the \planck~2018 $3\sigma$ priors using temperature and polarization power spectra without lensing (see the ``TT,TE,EE+lowE'' column of Table~2 in Ref.~\cite{Planck:2018vyg}).}
    \label{tab:cosmo_params}
    \centering
    \renewcommand{\arraystretch}{1.5}

\begin{tabular}{c|c|c}
    Parameter & Prior & Posterior \\ \hline \hline
    $\Omega_\mm$ (linear) &
    $\mathcal{N}(0.317, 0.025)$ &
    $0.312^{+0.011}_{-0.011}$ \\
    $\Omega_\mm$ (non-linear) &
    $\mathcal{N}(0.317, 0.025)$ &
    $0.311^{+0.010}_{-0.011}$ \\ \hline

    $h$ (linear) &
    $\mathcal{N}(0.673, 0.018)$ &
    $0.681^{+0.017}_{-0.017}$ \\
    $h$ (non-linear) &
    $\mathcal{N}(0.673, 0.018)$ &
    $0.664^{+0.017}_{-0.016}$ \\ \hline

    $\Omega_b$ (linear) &
    $\mathcal{N}(0.0494, 0.0021)$ &
    $0.0489^{+0.0019}_{-0.0020}$ \\
    $\Omega_b$ (non-linear) &
    $\mathcal{N}(0.0494, 0.0021)$ &
    $0.0488^{+0.0019}_{-0.0020}$ \\ \hline

    $n_s$ (linear) &
    $\mathcal{N}(0.965, 0.013)$ &
    $0.968^{+0.013}_{-0.013}$ \\
    $n_s$ (non-linear) &
    $\mathcal{N}(0.965, 0.013)$ &
    $0.970^{+0.012}_{-0.013}$ \\ \hline

    $A_s$ (linear) &
    $\mathcal{N}(2.10, 0.10)\times 10^{-9}$ &
    $(2.10^{+0.10}_{-0.10})\times 10^{-9}$ \\
    $A_s$ (non-linear) &
    $\mathcal{N}(2.10, 0.10)\times 10^{-9}$ &
    $(2.04^{+0.10}_{-0.11})\times 10^{-9}$ \\
\end{tabular}

\end{table*}

%\pagebreak
\newpage

\bibliography{Jhat_LSSxCMBlens}% Produces the bibliography via BibTeX.
\bibliographystyle{apsrev4-1}

\end{document}